\documentclass[a4paper, amsfonts, amssymb, amsmath,  showkeys,superscriptaddress, nofootinbib, aps,  twocolumn, prb, floatfix]{revtex4-2}
\usepackage[english]{babel}
\usepackage{graphicx}
\usepackage{braket}
\usepackage{bm}
\usepackage{physics}
\usepackage{amsmath,amsfonts,amssymb}
\usepackage{xfrac}
\usepackage{dsfont}
\usepackage[colorlinks=true, linkcolor=blue, citecolor=blue, urlcolor=blue]{hyperref}
\usepackage[most]{tcolorbox}
\usepackage{comment}

\usepackage[normalem]{ulem}

\newcommand{\appropto}{\mathrel{\vcenter{
  \offinterlineskip\halign{\hfil$##$\cr
    \propto\cr\noalign{\kern2pt}\sim\cr\noalign{\kern-2pt}}}}}

\newcommand{\ro}[1]{{\color{red}#1}}

\definecolor{CodexBlue}{RGB}{0,70,180}

\newtcolorbox{blackblock}{
  enhanced, breakable, colback=white, colframe=black, coltitle=black, coltext=black,
  boxrule=0.5pt, arc=2mm, outer arc=2mm, arc is angular, top=2pt, bottom=2pt, left=4pt, right=4pt,
  before skip=10pt, after skip=10pt, fonttitle=\bfseries, title={}
}
\newtcolorbox{redblock}{
  enhanced, breakable, colback=red!5!white, colframe=red!75!black, coltitle=black, coltext=black,
  boxrule=0.5pt, arc=2mm, outer arc=2mm, arc is angular, top=2pt, bottom=2pt, left=4pt, right=4pt,
  before skip=10pt, after skip=10pt, fonttitle=\bfseries, title={}
}

\begin{document}
\title{Microscopic origin of third-neighbor-dominated magnetoelectric coupling in CoI$_2$}
\author{Ryota Ono}
\email[Corresponding author: ]{ryota.ono.gm@gmail.com}
\affiliation{Advanced Science Research Center, Japan Atomic Energy Agency, 2-4 Shirakata, Tokai-mura, Ibaraki, 319-1195, Japan}

\begin{abstract}
The out-of-plane polarization observed in the triangular-lattice helimagnet CoI$_2$ cannot be explained by the conventional Katsura--Nagaosa--Balatsky mechanism for intralayer bonds in the proposed in-plane spin spiral structures.
To clarify its origin, we derive polarization operators for the spin--orbit-entangled Kramers doublets of Co$^{2+}$ ions from a realistic multiorbital Hubbard model.
The resulting model qualitatively accounts for the observed polarization components and reveals that third-nearest-neighbor bonds dominate the polarization near the relaxed structure.
We show that the trigonal crystal field controls the local Kramers-doublet composition, leading to the suppression of nearest-neighbor polarization through cancellation between orbital contributions.
Comparison with CoBr$_2$ reveals that the larger third-neighbor magnetoelectric coupling in CoI$_2$ originates mainly from enhanced spin-dependent position matrix elements rather than hopping integrals.
Perturbative analysis relates this enhancement to ligand spin--orbit coupling and the $p$--$d$ energy separation.
Our results identify local crystal fields and ligand electronic states as microscopic factors controlling the spatial hierarchy and strength of magnetoelectric couplings.
\end{abstract}

\maketitle

\section{Introduction}

Magnetically induced ferroelectricity couples magnetic order to electric polarization, enabling their control by electric and magnetic fields~\cite{Tokura2014,Fiebig2016,Spaldin2019}.
In type-II multiferroics, magnetic order can break inversion symmetry and induce spontaneous polarization even if the crystal itself is centrosymmetric~\cite{Mostovoy2006,Cheong2007}.
CoI$_2$ is one such example.
This triangular-lattice van der Waals magnet develops both in-plane and out-of-plane polarization in its helimagnetic phase~\cite{Kurumaji2013}.
Two cycloidal magnetic orders with propagation vectors $\mathbf q_1=(1/12,1/12,1/2)$ and $\mathbf q_2=(1/8,0,1/2)$ with spins rotating in triangular lattice $ab$-plane were proposed to coexist in this phase~\cite{Kuindersma1981,Mekata1992}.
\ro{
}

The conventional Katsura--Nagaosa--Balatsky (KNB) mechanism gives the bond polarization $\mathbf{P}_{ij}\propto\hat{\mathbf{R}}_{ij}\times(\mathbf{e}_i\times\mathbf{e}_j)$~\cite{Katsura2005}, where $\hat{\mathbf{R}}_{ij}$ is the unit vector along the bond $ij$ and $\mathbf{e}_i$ is the unit vector along the local spin at site $i$.
For spins rotating in the $ab$ plane, this mechanism produces only in-plane polarization from the intralayer Co--Co bonds and cannot account for the observed out-of-plane component.
Therefore, spin-dependent single-ion polarization was suggested as a possible alternative~\cite{Arima2007,Kurumaji2013}.
However, such polarization vanishes within the Kramers pseudospin-$1/2$ doublet of Co$^{2+}$~\cite{Ono2020}.
More generally, antisymmetric bond polarization beyond the conventional KNB form is allowed even for centrosymmetric bonds~\cite{Kaplan2011,Xiang2011,Solovyev2021}.
Although the single-ion mechanism is often referred to as the $p$--$d$ hybridization mechanism, ligand hybridization can also contribute to this intersite polarization~\cite{PhysRevB.76.144424}.


Besides the form of the magnetically induced polarization operator, another important question is which bonds contribute most strongly to the polarization.
Although short-range bonds are generally expected to be important, a recent study of the related compound NiI$_2$ revealed that third-nearest-neighbor (3NN) bonds contribute comparably to nearest-neighbor (NN) bonds~\cite{Pan2026}.
This unusually long-range contribution was attributed to strong Ni $e_g$--I $p$ hopping.
The importance of 3NN magnetoelectric couplings was also demonstrated in NiI$_2$ and NiBr$_2$ monolayers under strain~\cite{Ghojavand2026}.
Since NiI$_2$ and CoI$_2$ have similar crystal structures, 3NN polarization may also be important in CoI$_2$.
However, their local electronic states differ. 
Ni$^{2+}$ ($3d^8$) carries $S=1$, whereas Co$^{2+}$ ($3d^7$) forms a Kramers pseudospin-$1/2$ doublet.
Furthermore, previous studies of CoI$_2$ identified strong bond-dependent magnetic exchange, including Kitaev interactions associated with ligand-mediated $t_{2g}$--$e_g$ hopping~\cite{Kim2023,Zhu2023,Ma2025}.
These results suggest that several orbital channels may contribute to electric polarization, but their relative importance remains unknown.
It is therefore necessary to determine both the relative importance of NN and 3NN bonds and the microscopic orbital contributions to their polarization.

In this paper, we derive polarization operators for CoI$_2$ from a realistic multiorbital Hubbard model and show that they qualitatively account for the observed polarization.
We find that 3NN bonds dominate the polarization near the relaxed structure owing to both the magnetic structure factors and the suppression of NN polarization.
The latter originates from cancellation between orbital contributions controlled by the local Kramers-doublet composition.
Comparison with CoBr$_2$ further reveals that the stronger 3NN magnetoelectric coupling in CoI$_2$ originates mainly from enhanced spin-dependent position matrix elements.
We relate this enhancement to the ligand spin--orbit coupling and the $p$--$d$ energy separation.

\begin{figure}[htbp]
\centering
\includegraphics[keepaspectratio, scale=0.095]{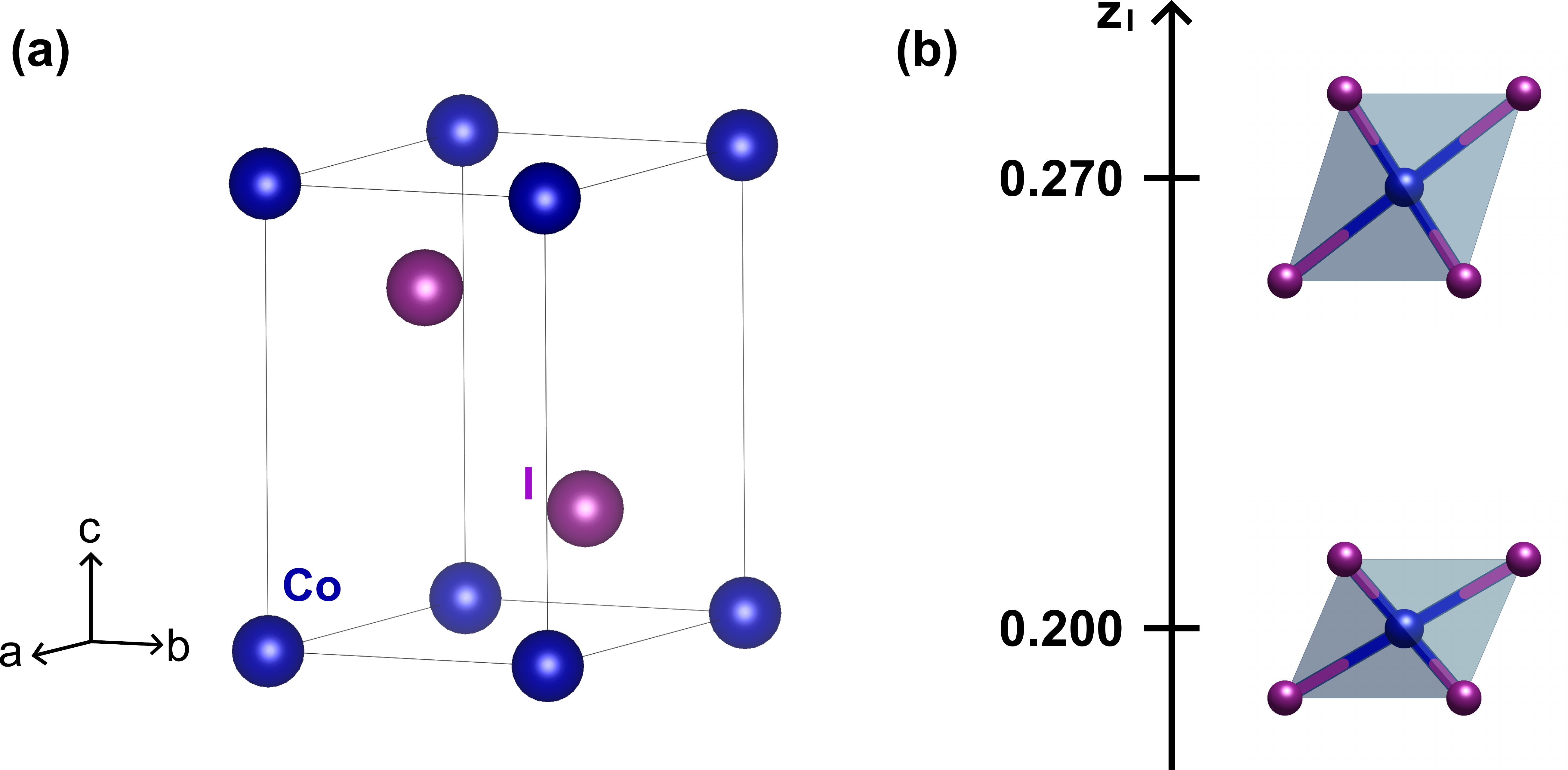}
\caption{
Crystal structure of CoI$_2$.
(a) Unit cell.
(b) Trigonal distortion of the CoI$_6$ octahedron as $z_{\mathrm I}$ varies.
Blue and purple spheres represent Co and I atoms, respectively.
} \label{fig:structure}
\end{figure}

\section{Crystal structure and electronic models}
\label{sec:methods}

CoI$_2$ crystallizes in the CdI$_2$-type layered structure with space group $P\bar{3}m1$ (No.~164) and lattice parameters $a=3.96$~\AA{} and $c=6.65$~\AA{}~\cite{Ferrari1929,McGuire2017}.
Figure~\ref{fig:structure}(a) shows the crystal structure, where Co ions form a triangular lattice of edge-sharing CoI$_6$ octahedra.
The Co and I atoms occupy the Wyckoff positions $1a$ $(0,0,0)$ and $2d$ $(1/3,2/3,z_{\mathrm I})$, respectively.
The CoI$_2$ layers are stacked along the $c$ axis and separated by van der Waals gaps.

The iodine coordinate $z_{\mathrm I}$ controls the trigonal distortion of the CoI$_6$ octahedra, as shown in Fig.~\ref{fig:structure}(b).
For fixed lattice parameters, the octahedra are regular at $z_{\mathrm I}=a/(\sqrt{6}c)\simeq0.243$.
Smaller $z_{\mathrm I}$ gives trigonal compression, whereas larger $z_{\mathrm I}$ gives trigonal elongation along the $c$ axis.
Since the iodine position in CoI$_2$ is not well established experimentally, we examine the dependence of the polarization on $z_{\mathrm I}$ by varying it from $z_{\mathrm I}=0.200$ to $z_{\mathrm I}=0.270$.

\begin{figure*}[t]
\centering
\includegraphics[width=\textwidth]{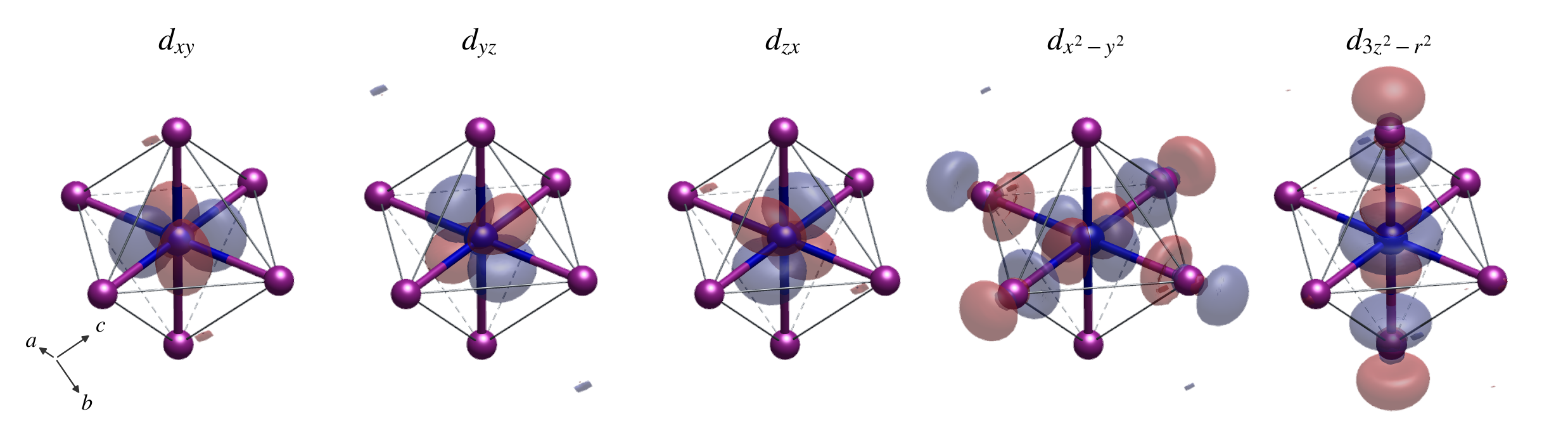}
\caption{
Co $3d$ Wannier functions at $z_{\mathrm I}=0.240$, shown in a CoI$_6$ octahedron.
The orbital labels refer to the local octahedral axes.
Red and blue lobes indicate positive and negative isosurfaces, respectively.
Spheres represent the central Co and six I atoms, gray lines indicate the octahedron, and arrows indicate the crystallographic $a$, $b$, and $c$ directions.
}
\label{fig:co_wannier_functions}
\end{figure*}

We calculate the electronic structure of CoI$_2$ using density functional theory as implemented in FPLO~\cite{Koepernik1999,Opahle1999}, with the Perdew--Burke--Ernzerhof (PBE) exchange--correlation functional within GGA~\cite{GGA}.
Spin-orbit coupling (SOC) is included using the fully relativistic Dirac formalism.
We first optimize the iodine position while keeping the experimental lattice parameters fixed and obtain $z_{\mathrm I}\simeq0.240$.
To examine the effects of trigonal distortion, we also perform calculations for different $z_{\mathrm I}$.
For each structure, we construct maximally projected Wannier functions for the Co $3d$ orbitals~\cite{Koepernik_wannier}.
The local orbital axes are defined from the three pairs of opposite Co--I bonds using symmetric orthogonalization.
Figure~\ref{fig:co_wannier_functions} shows the five spinless Co $3d$ Wannier functions at $z_{\mathrm I}=0.240$.
The $e_g$ Wannier functions ($d_{x^2-y^2}$ and $d_{3z^2-r^2}$) have substantial weight on neighboring I atoms, indicating strong Co $e_g$--I $p$ hybridization.

The on-site Coulomb interactions were calculated using the constrained random-phase approximation (cRPA)~\cite{Ferdi}.
The resulting effective $d$-only Hubbard model for Co-$3d$ orbitals is given as
\begin{widetext}
\begin{equation}
\hat{\mathcal{H}}
=
\sum_{ij}\sum_{\sigma\sigma'}\sum_{ab}
t_{ij}^{ab\sigma\sigma'}
\hat{c}_{ia\sigma}^{\dagger}\hat{c}_{jb\sigma'}
+
\frac{1}{2}
\sum_i\sum_{\sigma\sigma'}\sum_{abcd}
U^{abcd}
\hat{c}_{ia\sigma}^{\dagger}
\hat{c}_{ic\sigma'}^{\dagger}
\hat{c}_{id\sigma'}
\hat{c}_{ib\sigma},
\end{equation} 
\end{widetext}
where $\hat{c}_{ia\sigma}^{\dagger}$ ($\hat{c}_{ia\sigma}$) creates (annihilates) an electron in orbital $a$ with spin $\sigma$ on site $i$.
The first term is one-electron part including hopping and on-site SOC and crystal field energies.

We approximate the Coulomb tensor by three orbital independent parameters. 
The intraorbital repulsion $U$, interorbital repulsion $U'$, and Hund's coupling $J_{\mathrm H}$, defined as
$
U=\langle U^{aaaa}\rangle,\quad
U'=\langle U^{aabb}\rangle,\quad
J_{\mathrm H}=\langle U^{abba}\rangle=\langle U^{abab}\rangle,
$
where $\langle\cdots\rangle$ denotes the average over orbital indices, with $a\ne b$ for $U'$ and $J_{\mathrm H}$.
For $z_{\mathrm I}=0.240$, we obtain $U=3.29$ eV, $U'=2.07$ eV, and $J_{\mathrm H}=0.53$ eV.
We use these values for all $z_{\mathrm I}$.

We diagonalize the on-site Hamiltonian for $d^7$ state of Co$^{2+}$, including the crystal field, spin-orbit coupling, and Coulomb interactions.
The ground state is a Kramers doublet $\ket{\pm}$, separated from the first excited state by $\Delta_{\mathrm{loc}}=14$--$29$ meV over the studied range of $z_{\mathrm I}$.
The smallest gap occurs at $z_{\mathrm I}=0.200$.
Since this gap is much larger than the exchange interactions of a few meV, the low-energy states can be described by pseudospin-$1/2$.

Next, we derive the effective polarization model from the Wannier function representation of the modern theory of polarization in solids
\begin{align}
\hat P^\alpha
=
-\frac{e}{V}\hat{\mathcal R}^{\alpha},
\label{eq:pol}
\end{align}
where $e$, $V$, $\hat{\mathcal R}^{\alpha}=\sum_{ij}\sum_{\sigma\sigma'}\sum_{ab}
r_{ij}^{\alpha; ab\sigma\sigma'}
\hat{c}_{ia\sigma}^{\dagger}\hat{c}_{jb\sigma'}$ ($\alpha=x,y,z$) are elementary charge, unit cell volume and position operator in Wannier basis, respectively
~\cite{King-Smith1993,Resta2010}.

We then include the first-order corrections to the wave functions in the hopping parameters, following Refs.~\cite{Ono2020,Solovyev2021, Solovyev2025}.
This leads to the first-order perturbation of wave function:
\begin{align}
|\widetilde{\mu,\nu}\rangle
=
|\mu,\nu\rangle
-
\sum_{\eta\in Q_{ij}}
\frac{
|\eta\rangle
\mel{\eta}{\hat{\mathcal H}_{\mathrm t}}{\mu,\nu}
}{E_\eta-E_0},
\end{align}
where $Q_{ij}=(d_i^8,d_j^6)\oplus(d_i^6,d_j^8)$ is the excited subspace.
Evaluating the polarization operator between these perturbed states and retaining terms first-order in the hopping parameters, we obtain
\begin{align}
\langle\mu,\nu|P_{ij}^{\alpha(1)}|\mu',\nu'\rangle
=
\langle\mu,\nu|
\hat{\mathcal D}_{ij}^{\alpha}
+\hat{\mathcal D}_{ji}^{\alpha}
|\mu',\nu'\rangle,
\label{eq:pol_perturb}
\end{align}
where 
\begin{align}
\hat{\mathcal D}_{ij}^{\alpha}
=
\frac{e}{V}
\sum_{\eta\in(d_i^8,d_j^6)}
\frac{
\hat{\mathcal R}^{\alpha}
|\eta\rangle\langle\eta|
\hat{\mathcal H}_{\mathrm t}
+\mathrm{H.c.}
}{E_\eta-E_0}.
\end{align}
This polarization $P_{ij}^{\alpha(1)}$ is then mapped on to an effective pseudospin-1/2 model in terms of pseudospin $\mathbf e_i = (e_x, e_y, e_z)$ as $\vec{\mathcal P}_s=\sum_{\langle ij\rangle}\mathbf e_i^{\mathsf T} \vec{\mathsf P}_{ij}\mathbf e_j$, where $\vec{\mathsf P}_{ij}$ is a $3 \times 3 \times 3$ tensor. This polarization tensor depends on both hopping parameters and position matrix elements.

All Co--Co bonds, including intralayer and interlayer bonds, are centrosymmetric. 
For centrosymmetric bonds, the polarization is antisymmetric under interchange of the two pseudospins~\cite{Solovyev2021}.
The bond polarization is then written as
\begin{equation}
\mathbf P_{ij}
=
\mathsf A_{ij}
(\mathbf e_i\times\mathbf e_j),
\label{eq:bond_polarization}
\end{equation}
where $\mathsf A_{ij}$ is a $ 3 \times 3$ tensor.

\begin{figure}[htbp]
\centering
\includegraphics[keepaspectratio, scale=0.125]{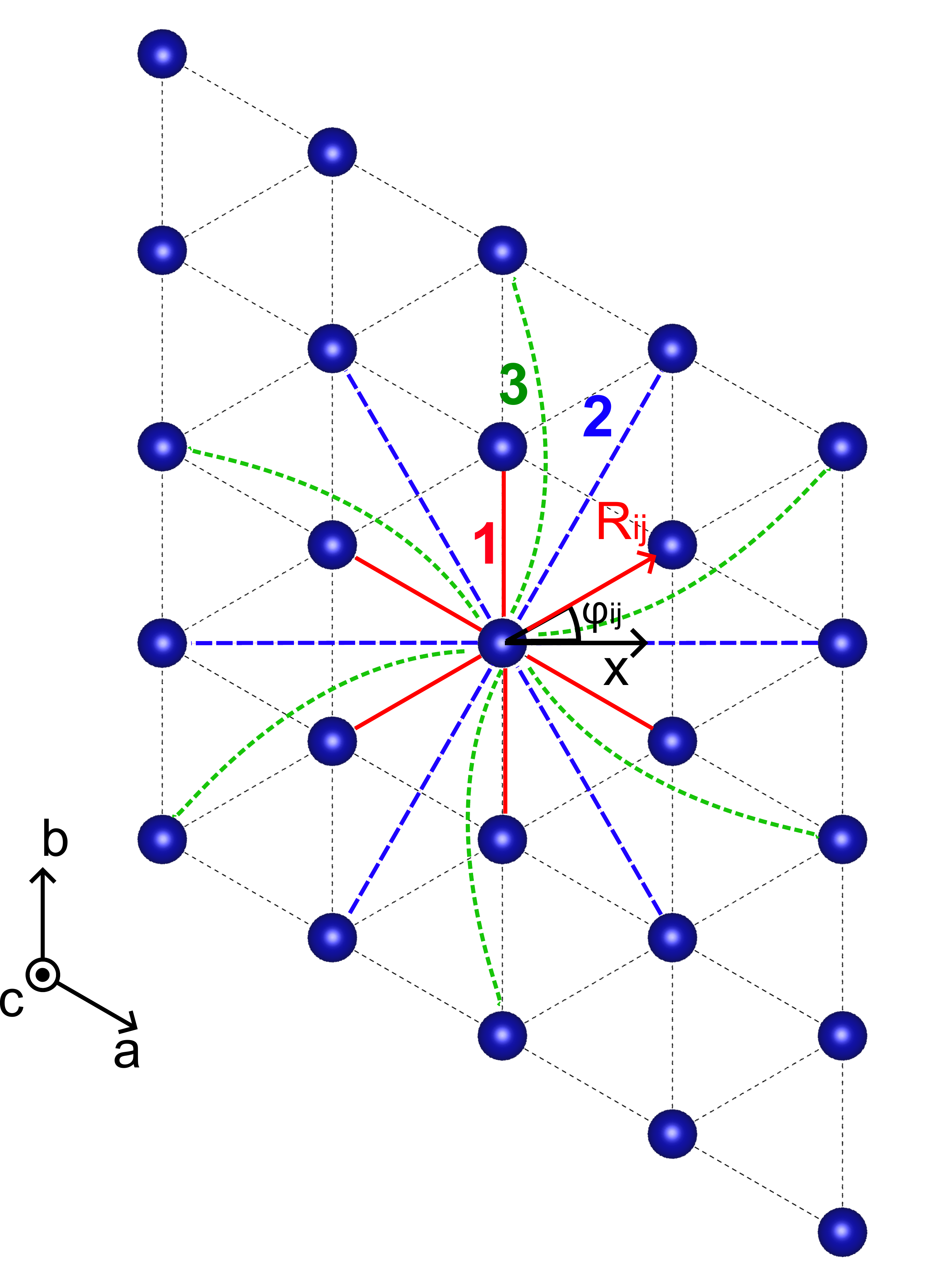}
\caption{
NN, 2NN, and 3NN Co--Co bonds in the $ab$ plane, shown in red, blue, and green, respectively.
Blue spheres represent Co atoms.
The angle $\phi_{ij}$ is measured counterclockwise from the positive Cartesian $x$ axis to the bond vector $\mathbf R_{ij}=\mathbf r_j-\mathbf r_i$.
} \label{fig:bonds}
\end{figure}

For the intralayer NN ($m=1$), 2NN ($m=2$), and 3NN ($m=3$) bonds, the polarization tensors take the following symmetry allowed forms:
\begin{widetext}
\begin{align}
\mathsf A_{ij}
&=
\begin{pmatrix}
-p_0^{(m)}\sin3\phi_{ij}+p_1^{(m)}\sin\phi_{ij}
&
p_1^{(m)}\cos\phi_{ij}
&
p_2^{(m)}\sin\phi_{ij}
\\
p_1^{(m)}\cos\phi_{ij}
&
-p_0^{(m)}\sin3\phi_{ij}-p_1^{(m)}\sin\phi_{ij}
&
-p_2^{(m)}\cos\phi_{ij}
\\
p_3^{(m)}\sin\phi_{ij}
&
-p_3^{(m)}\cos\phi_{ij}
&
-p_4^{(m)}\sin3\phi_{ij}
\end{pmatrix},
\qquad (m=1,3),
\label{eq:Aij_13}
\\
\mathsf A_{ij}
&=
\begin{pmatrix}
p_0^{(2)}\sin\phi_{ij}
&
p_0^{(2)}\cos\phi_{ij}+p_1^{(2)}\cos3\phi_{ij}
&
-p_2^{(2)}\sin\phi_{ij}
\\
p_0^{(2)}\cos\phi_{ij}-p_1^{(2)}\cos3\phi_{ij}
&
-p_0^{(2)}\sin\phi_{ij}
&
p_2^{(2)}\cos\phi_{ij}
\\
-p_3^{(2)}\sin\phi_{ij}
&
p_3^{(2)}\cos\phi_{ij}
&
0
\end{pmatrix},
\qquad (m=2).
\label{eq:Aij_2}
\end{align}
\end{widetext}
For the bond vector $\mathbf R_{ij}=\mathbf r_j-\mathbf r_i$, $\phi_{ij}=\operatorname{atan2}(R_{ij}^y,R_{ij}^x)$ is the azimuth in the Cartesian frame of the polarization tensors (see Fig.~\ref{fig:bonds} for the definition of $\phi_{ij}$).
The conventional KNB mechanism corresponds to $\mathsf A_{ij}\propto[\hat{\mathbf R}_{ij}\times]$, whereas the bond symmetry of CoI$_2$ allows additional tensor components.

For pseudospins rotating in the $ab$ plane, the conventional KNB form gives only in-plane polarization.
In contrast, the $p_4^{(1)}$ and $p_4^{(3)}$ terms allow finite $P_c$.
The 2NN bonds do not contribute to $P_c$ in this case.

\section{Polarization in spin spiral states}
\subsection{Polarization in experimental spin spiral structures}
\label{sec:polarization_ex}

To analyze the magnetically induced polarization, we employ the single-$q$ spiral Ansatz
\begin{equation}
\mathbf e_{\mathbf R_i}
=
\hat{\mathbf n}_1\cos\Phi_{i}
+
\hat{\mathbf n}_2\sin\Phi_{i},
\label{eq:spiral_ansatz}
\end{equation}
where $\Phi_{i}=2\pi\mathbf q\cdot\mathbf R_i$, $\mathbf q$ is the spiral propagation vector and $\mathbf R_i$ is a lattice vector.
The orthonormal vectors $\hat{\mathbf n}_1$ and $\hat{\mathbf n}_2$ define the spiral plane. 
We define $\mathbf q_{ab}$ as the in-plane component of $\mathbf q$, and $\hat{\mathbf c}$ be the unit vector along the crystallographic $c$ axis. 
We choose $\hat{\mathbf n}_1=\hat{\mathbf q}_{ab}\equiv\mathbf q_{ab}/|\mathbf q_{ab}|$, and $\hat{\mathbf n}_2=\hat{\mathbf c}\times\hat{\mathbf q}_{ab}$. 
This gives $\hat{\mathbf n}_1\times\hat{\mathbf n}_2=\hat{\mathbf c}$, so the spins lie in the $ab$ plane.

\begin{figure}[htbp]
\centering
\includegraphics[width=\columnwidth]{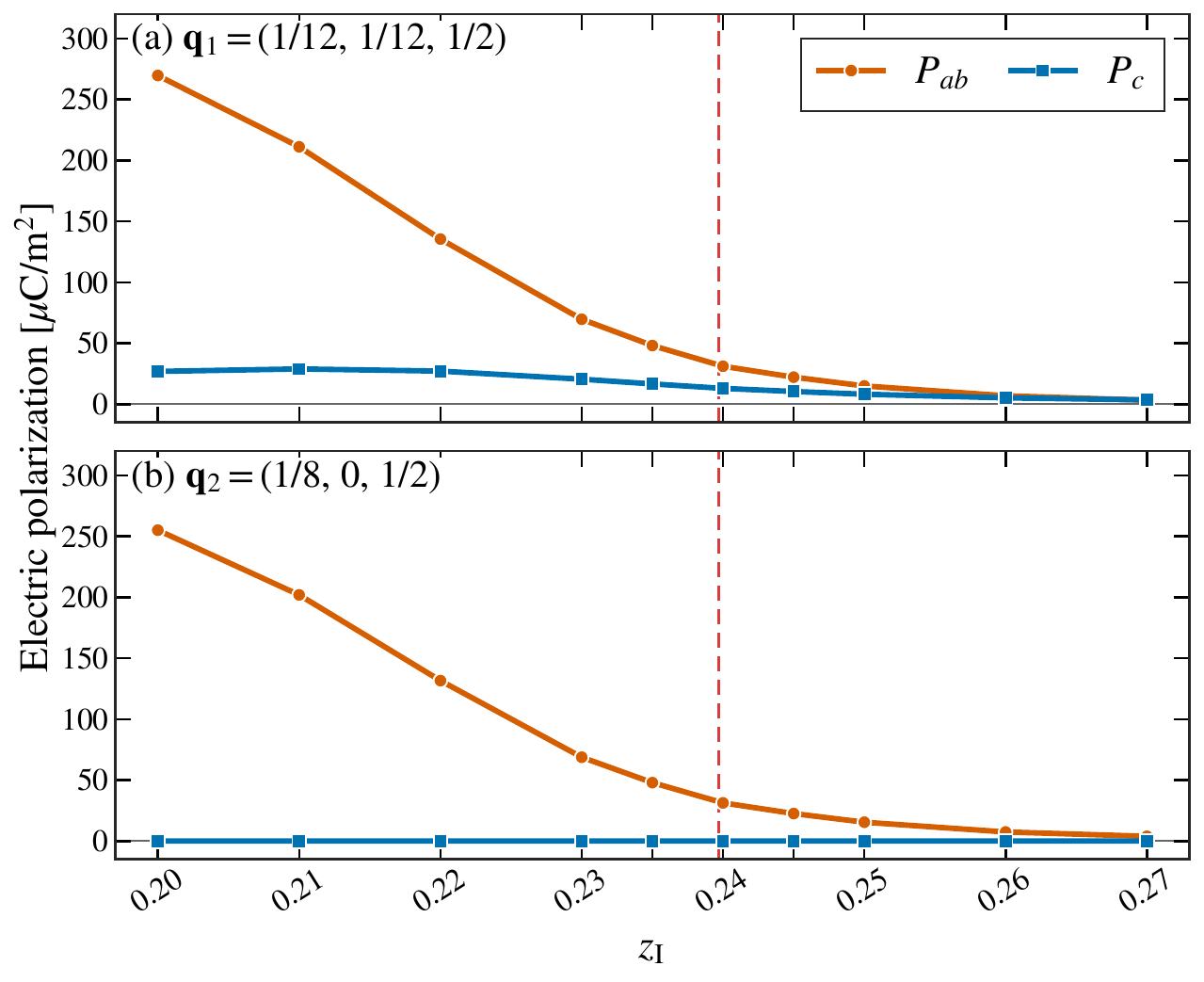}
\caption{
In-plane polarization magnitude $P_{ab}$ and out-of-plane component $P_c$ of CoI$_2$ as functions of $z_{\mathrm I}$ for (a) the $\mathbf q_1$ and (b) the $\mathbf q_2$ single-$q$ spirals.
The spins rotate in the $ab$ plane.
Red dashed lines mark the relaxed structure at $z_{\mathrm I}\simeq0.240$.
} \label{fig:Pvsq}
\end{figure}

Using the spiral Ansatz and the bond polarization expressions in Eqs.~\eqref{eq:bond_polarization}--\eqref{eq:Aij_2}, we calculate the magnetically induced polarization for the $\mathbf q_1$ and $\mathbf q_2$ spiral states.
We use $P_c=\mathbf P\cdot\hat{\mathbf c}$ for the out-of-plane component, and $P_{ab}=\sqrt{P_x^2+P_y^2}$ for the in-plane magnitude.
In Fig.~\ref{fig:Pvsq}, we show the magnetically induced polarization in $\mathbf q_1$ and $\mathbf q_2$ state calculated using our model parameters.
For the $\mathbf q_1$ state, both $P_{ab}$ and $P_c$ are finite.
In contrast, the $\mathbf q_2$ state has only $P_{ab}$, with vanishing $P_c$.
These results qualitatively agree with the symmetry analysis of the two spiral states and the experimentally observed polarization~\cite{Kurumaji2013}.
In addition, $P_{ab}$ is larger than $P_c$ over the studied range of $z_{\mathrm I}$.
At $z_{\mathrm I}=0.240$, the $\mathbf q_1$ spiral gives $P_{ab}=31.12$ and $P_c=12.95$ $\mu\mathrm{C}/\mathrm{m}^2$, and the $\mathbf q_2$ spiral gives $P_{ab}=31.34$ and $P_c\simeq0$ $\mu\mathrm{C}/\mathrm{m}^2$.
Experimentally, the in-plane polarization is around $8$ $\mu\mathrm{C}/\mathrm{m}^2$, with $P_c/P_{ab}\simeq0.3$~\cite{Kurumaji2013}.
The calculated polarization is of the same order of magnitude, with a somewhat larger $P_c/P_{ab}$ ratio for $\mathbf q_1$.
Note that our calculations include only the electronic contribution to the polarization, neglecting magnetically induced ionic displacements.
Thus, the microscopic polarization model qualitatively accounts for both the in-plane and out-of-plane polarization observed in CoI$_2$.

\subsection{Polarization under spiral-plane rotation}

\begin{figure}[htbp]
\centering
\includegraphics[width=\columnwidth]{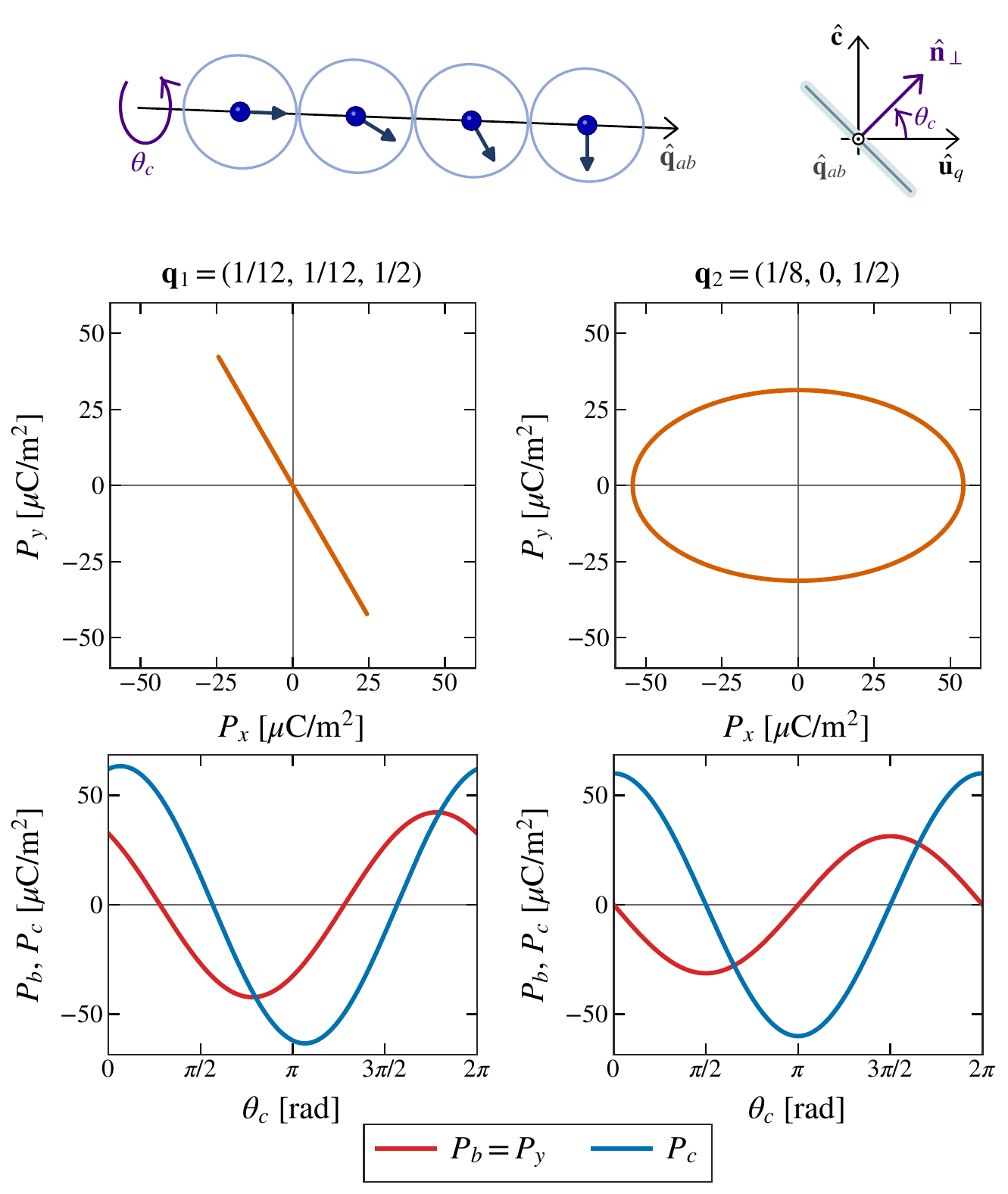}
\caption{
Dependence of the magnetically induced polarization in CoI$_2$ on the spiral-plane rotation angle $\theta_c$ for the $\mathbf q_1$ and $\mathbf q_2$ states at $z_{\mathrm I}=0.240$.
The upper-left schematic indicates the spin spiral on Co sites (blue), with dark arrows denoting spins and circles indicating their rotation planes.
The upper-right schematic indicates $\theta_c$ in a view along $\hat{\mathbf q}_{ab}$. The purple arrow denotes the spiral-plane normal $\hat{\mathbf n}_{\perp}$.
The middle panels show the in-plane polarization trajectories in the $(P_x,P_y)$ plane.
The lower panels show $P_b=P_y$ and $P_c$ as functions of $\theta_c$.
The left and right plots correspond to $\mathbf q_1$ and $\mathbf q_2$, respectively.
} \label{fig:rotation}
\end{figure}

We next examine the dependence of polarization in CoI$_2$ on the spiral-plane orientation for the propagation vectors $\mathbf{q}_1$ and $\mathbf{q}_2$ (top panel of Fig.~\ref{fig:rotation}).
We set $\hat{\mathbf n}_1=\hat{\mathbf q}_{ab}$,  and define $\hat{\mathbf u}_q=\hat{\mathbf c}\times\hat{\mathbf q}_{ab}$.
The spiral plane is rotated about $\hat{\mathbf q}_{ab}$ according to
\begin{align}
&\hat{\mathbf n}_2(\theta_c)
=\sin\theta_c\,\hat{\mathbf u}_q-\cos\theta_c\,\hat{\mathbf c},\\
&\hat{\mathbf n}_{\perp}(\theta_c)
=\hat{\mathbf n}_1\times\hat{\mathbf n}_2
=\cos\theta_c\,\hat{\mathbf u}_q+\sin\theta_c\,\hat{\mathbf c}.
\end{align}
The spiral plane contains the $c$ axis at $\theta_c=0$ and coincides with the $ab$ plane at $\theta_c=\pi/2$.
Since the polarization is linear in $\hat{\mathbf n}_{\perp}$, Eq.~(\ref{eq:bond_polarization}) gives
\begin{equation}
\mathbf P(\mathbf q,\theta_c)
=
\mathbf P(\mathbf q,0)\cos\theta_c
+
\mathbf P(\mathbf q,\pi/2)\sin\theta_c.
\end{equation}

Figure~\ref{fig:rotation} shows the polarization as a function of $\theta_c$ at $z_{\mathrm I}=0.240$.
For $\mathbf q_1$, the in-plane polarization remains perpendicular to $\hat{\mathbf q}_{ab}$, tracing a straight line in the $(P_x,P_y)$ plane.
In contrast, the in-plane polarization for $\mathbf q_2$ traces an ellipse.
This difference follows from the twofold rotational symmetries of the crystal, which impose different constraints on the two propagation vectors~\cite{FN}.
The out-of-plane polarization $P_c$ also shows distinct angular dependencies.
$P_c$ contains both $\cos\theta_c$ and $\sin\theta_c$ terms for $\mathbf q_1$, whereas only the $\cos\theta_c$ term is allowed for $\mathbf q_2$.
This difference is most visible at $\theta_c=\pi/2$, where $P_c$ is finite for $\mathbf q_1$ but vanishes for $\mathbf q_2$.

\section{Microscopic origin of the polarization}
\label{sec:microscopic}

\subsection{Bond contributions and magnetic structure factors}

\begin{figure*}[htbp]
\centering
\includegraphics[keepaspectratio, scale=0.5]{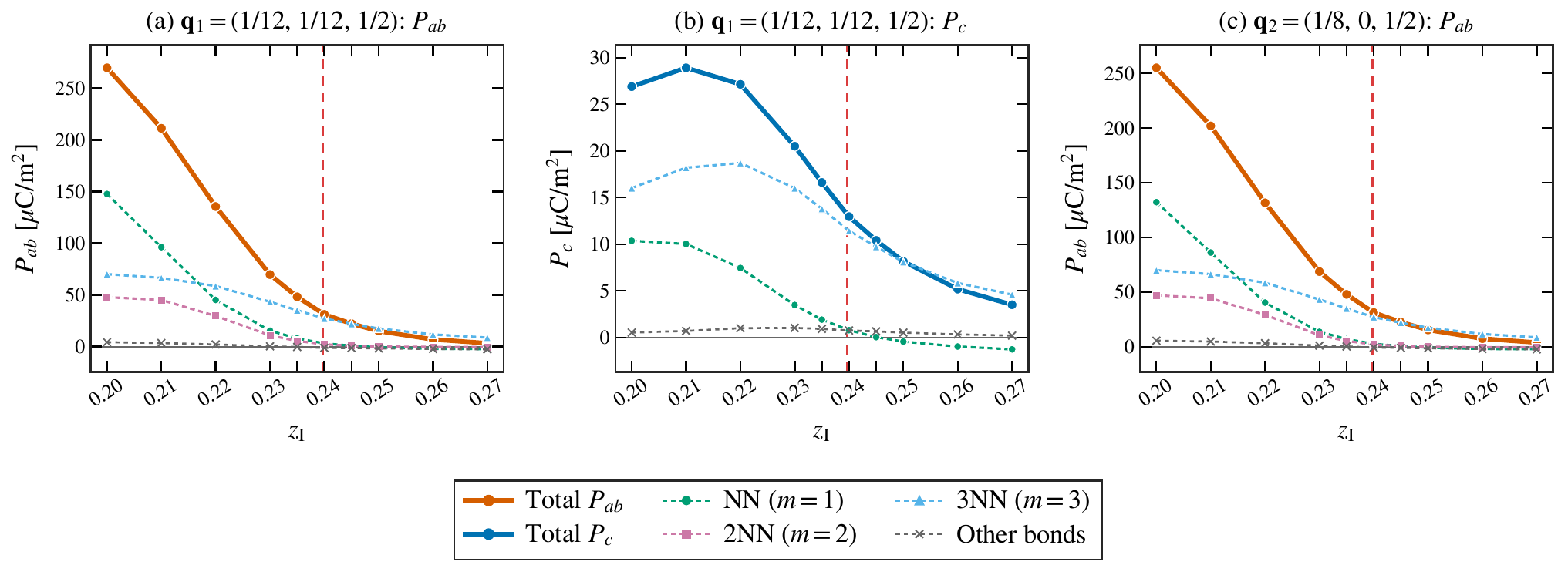}
\caption{
Contributions of different bond shells to the polarization in CoI$_2$ as functions of $z_{\mathrm I}$.
(a) and (b) show $P_{ab}$ and $P_c$, respectively, for the $\mathbf q_1$ spiral. 
(c) shows $P_{ab}$ for the $\mathbf q_2$ spiral.
Red dashed lines mark the relaxed structure at $z_{\mathrm I}\simeq0.240$.
}
\label{fig:P_bond}
\end{figure*}

To identify which bonds are responsible for the calculated polarization, we decompose it into contributions from individual bond shells.
Figure~\ref{fig:P_bond} shows the resulting contributions for the $\mathbf q_1$ and $\mathbf q_2$ spiral states as functions of $z_{\mathrm I}$.
Near the relaxed structure ($z_{\mathrm I}\simeq0.240$), the 3NN bonds dominate both $P_{ab}$ and $P_c$ for $\mathbf q_1$, and $P_{ab}$ for $\mathbf q_2$.
Contributions from other than $m=1$--$3$ bonds are negligible throughout the studied range of $z_{\mathrm I}$.
We therefore focus on these three bond shells in the following analysis.

To understand the dominant 3NN contribution, we first examine the role of magnetic structure factors.
For a single-$q$ spiral, the polarization is generally given by
\begin{equation}
P^\alpha(\mathbf q,\mathbf n)
=
\sum_{\langle ij\rangle}
\sum_{\beta}
\mathsf A_{ij}^{\alpha\beta}
\hat{n}_{\perp,\beta}
\sin(2\pi\mathbf q\cdot\mathbf R_{ij}),
\label{eq:spiral_polarization}
\end{equation}
where $\mathbf q$ is the propagation vector, $\mathbf{ \hat{n}}_\perp = \hat{\mathbf n}_1\times\hat{\mathbf n}_2 =  (\hat{n}_{\perp,x}, \hat{n}_{\perp,y}, \hat{n}_{\perp,z})$ is the normal to the spiral plane and $\mathbf R_{ij}=\mathbf r_j-\mathbf r_i$ is the bond vector.

Together with twofold symmetry and the threefold rotational symmetry of $m=1$--$3$ bonds, the polarization is written as
\begin{align}
&P_c(\mathbf q)
=p_4^{(1)} F_1(\mathbf q) +p_4^{(3)} F_3(\mathbf q),\\
&\mathbf P_{ab}(\mathbf q)
=\hat{\mathbf c}\times \left[ -p_2^{(1)}\mathbf G_1(\mathbf q) + p_2^{(2)}\mathbf G_2(\mathbf q) -p_2^{(3)}\mathbf G_3(\mathbf q) \right],
\label{eq:polarization_structure_factors}
\end{align}
where
\begin{align}
&F_m(\mathbf q)
=
\sum_{j=1}^{3}
\sin(2\pi\mathbf q\cdot\mathbf R_j^{(m)}),\\
&\mathbf G_m(\mathbf q)
=
\sum_{j=1}^{3}
\hat{\mathbf R}_j^{(m)}
\sin(2\pi\mathbf q\cdot\mathbf R_j^{(m)}).
\end{align}
Here, $\mathbf R_j^{(m)}$ denotes the three bond vectors related by the threefold rotation for the $m=1,2,3$ bonds.
They are defined as
\begin{align}
\mathbf R_1^{(1)} &= \mathbf a,
&
\mathbf R_2^{(1)} &= \mathbf b,
&
\mathbf R_3^{(1)} &= -\mathbf a-\mathbf b,
\\
\mathbf R_1^{(2)} &= \mathbf a-\mathbf b,
&
\mathbf R_2^{(2)} &= \mathbf a+2\mathbf b,
&
\mathbf R_3^{(2)} &= -2\mathbf a-\mathbf b,
\\
\mathbf R_j^{(3)} &= 2\mathbf R_j^{(1)},
\end{align}
where $\mathbf a$ and $\mathbf b$ are the in-plane primitive lattice vectors.
The unit bond vector is $\hat{\mathbf R}_j^{(m)}=\mathbf R_j^{(m)}/|\mathbf R_j^{(m)}|$.
For the experimental propagation vector of  $\mathbf q_1=(1/12,1/12,1/2)$, we obtain
\begin{equation}
\frac{F_3(\mathbf q_1)}{F_1(\mathbf q_1)}
=3+2\sqrt{3}\simeq6.46.
\end{equation}
Thus, the 3NN contribution to $P_c$ is strongly
enhanced by the magnetic structure factor.
For $\mathbf q_2=(1/8,0,1/2)$, $F_1 = F_3 = 0$, giving vanishing $P_c$.

For the in-plane polarization, the NN and 3NN magnetic structure factors satisfy
\begin{align}
\mathbf G_3(\mathbf q_1)&=(3-\sqrt{3})\mathbf G_1(\mathbf q_1),\\
\mathbf G_3(\mathbf q_2)&=\sqrt{2}\,\mathbf G_1(\mathbf q_2).
\end{align}
Thus, the magnetic structure factors enhance the 3NN contribution relative to NN by factors of approximately 1.27 and 1.41, respectively.
Furthermore, $|\mathbf G_3(\mathbf q_1)|=|\mathbf G_3(\mathbf q_2)|=\sqrt{3}$, explaining the nearly equal $P_{ab}$ for the two spiral states when 3NN bonds dominate.

These results indicate that the dominant 3NN polarization is determined by both magnetic structure factors and microscopic polarization coefficients.
In particular, the strong suppression of the NN contribution to $P_{ab}$ cannot be explained by the magnetic structure factors alone.
We therefore examine the orbital contributions to the coefficients $p_2^{(m)}$ and $p_4^{(m)}$.

\subsection{Orbital origin of NN suppression}

To this end, we decompose the hopping parameters and position matrix elements entering Eq.~\eqref{eq:pol_perturb} into blocks labeled by the $t_{2g}$ and $e_g$ orbitals.
For $A,B,C,D\in\{t_{2g},e_g\}$, we define
\begin{align}
\hat{\mathcal H}_{\mathrm t}^{AB}
&=
\sum_{ij}\sum_{\sigma\sigma'}\sum_{\substack{a\in A, b\in B}}
t_{ij}^{ab\sigma\sigma'}
\hat c_{ia\sigma}^{\dagger}\hat c_{jb\sigma'},\\
\hat{\mathcal R}^{\alpha;CD}
&=
\sum_{ij}\sum_{\sigma\sigma'}\sum_{\substack{a\in C, b\in D}}
r_{ij}^{\alpha;ab\sigma\sigma'}
\hat c_{ia\sigma}^{\dagger}\hat c_{jb\sigma'}.
\end{align}
The orbital-resolved contribution is then given by
\begin{align}
\hat{\mathcal D}_{ij}^{\alpha;ABCD}
=
\frac{e}{V}
\sum_{\eta\in(d_i^8,d_j^6)}
\frac{
\hat{\mathcal R}^{\alpha;DC}
|\eta\rangle\langle\eta|
\hat{\mathcal H}_{t}^{AB}
+\mathrm{H.c.}
}{E_\eta-E_0}.
\label{eq:D_orbital}
\end{align}
We decompose the polarization coefficients $p_2^{(m)}$ and $p_4^{(m)}$ in Eqs.~\eqref{eq:Aij_13} and \eqref{eq:Aij_2} into orbital contributions $[p_\nu^{(m)}]_{(AB,CD)}$, where $\nu=2,4$.

We divide the 16 orbital contributions into four groups.
In the $E$ group, both the hopping and position matrix elements are restricted to the $e_g$ orbitals.
In the $T$ group, both are restricted to the $t_{2g}$ orbitals.
The $M$ group is the sum of the following two contributions:
\begin{equation}
M_\nu^{(m)}\equiv [p_\nu^{(m)}]_{(t_{2g}e_g,\,t_{2g}e_g)}+[p_\nu^{(m)}]_{(e_gt_{2g},\,e_gt_{2g})}.
\label{eq:m_definition}
\end{equation}
The $R$ group contains the remaining 12 orbital contributions.

\begin{figure}[htbp]
\centering
\includegraphics[width=\columnwidth]{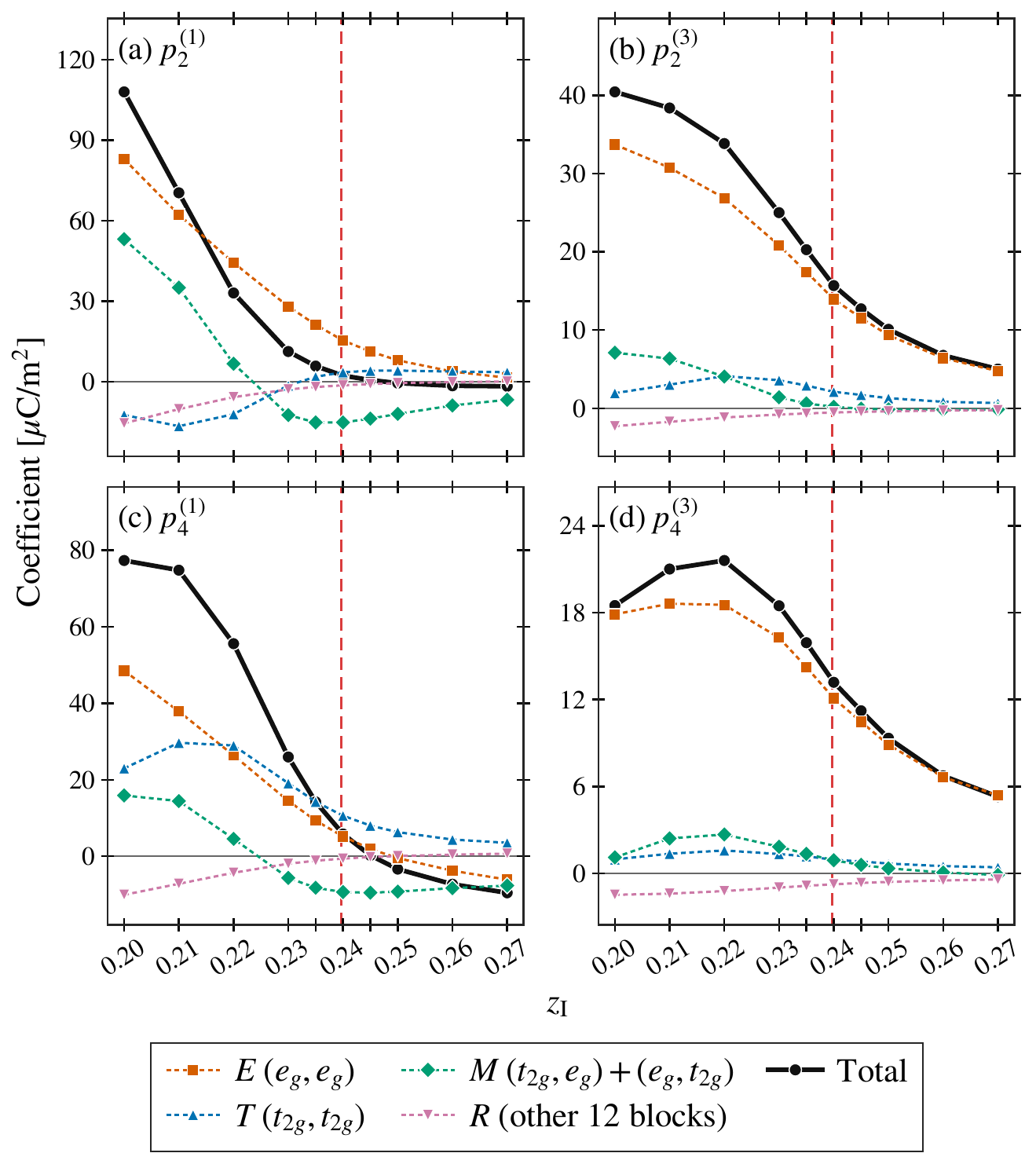}
\caption{
Orbital decomposition of the polarization coefficients in CoI$_2$: (a) $p_2^{(1)}$, (b) $p_2^{(3)}$, (c) $p_4^{(1)}$, and (d) $p_4^{(3)}$.
The labels $E$, $T$, $M$, and $R$ denote the orbital groups defined in the text, and the black curves show their sum.
Red dashed lines mark the relaxed structure at $z_{\mathrm I}\simeq0.240$.
} \label{fig:orbital_decomposition}
\end{figure}

Figure~\ref{fig:orbital_decomposition} shows the orbital decomposition of $p_2^{(m)}$ and $p_4^{(m)}$ for NN ($m=1$) and 3NN ($m=3$) bonds into the $E$, $T$, $M$, and $R$ groups.
Near the relaxed structure, the positive $E$ and negative $M$ contributions nearly cancel for NN bonds, strongly suppressing both $p_2^{(1)}$ and $p_4^{(1)}$.
In contrast, the 3NN coefficients $p_2^{(3)}$ and $p_4^{(3)}$ are dominated by the $E$ group, with much smaller contributions from the other groups.
The cancellation for NN bonds strongly depends on $z_{\mathrm I}$, and both NN coefficients become substantially larger at smaller $z_{\mathrm I}$.
Thus, the dominant 3NN polarization originates from the cancellation of orbital contributions to the NN coefficients, together with the magnetic structure factors of the spiral states.

\subsection{Role of Kramers doublet}

To understand the origin of the large negative $M$ contributions to $p_2^{(1)}$ and $p_4^{(1)}$, we analyze the local high-spin $d^7$ state in the $L_{\rm eff}=1$, $S=3/2$ manifold.
A minimal single-ion Hamiltonian on Co$^{2+}$ ion in CoI$_2$ is
\begin{equation}
\mathcal H_{\rm ion}=\omega_{\rm trig}\left[(L_{\rm eff}^z)^2-\frac{2}{3}\right]
+\lambda_{\rm eff}\,\mathbf L_{\rm eff}\cdot\mathbf S.
\label{eq:ion}
\end{equation}
The first and second terms describe the trigonal splitting and the effective SOC, respectively.
We fix $\lambda_{\rm eff}$ to the value of 25.9~meV obtained at $z_{\mathrm I}=0.240$.

\begin{figure}[t]
\centering
\includegraphics[width=\columnwidth,height=0.86\textheight,keepaspectratio]{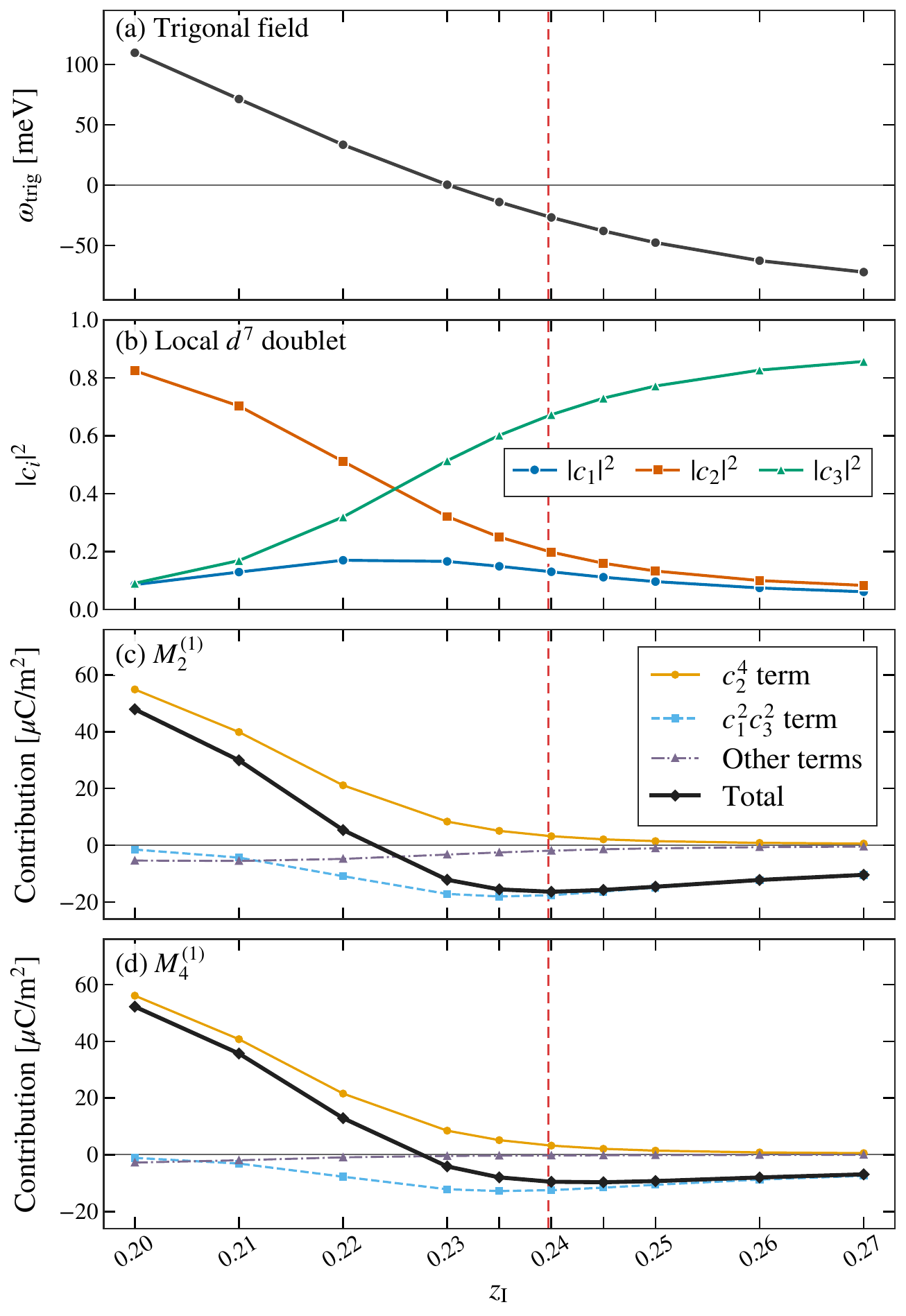}
\caption{
Trigonal splitting, local-doublet weights, and $M$ contributions for NN bonds in CoI$_2$ as functions of $z_{\mathrm I}$.
(a) Trigonal splitting $\omega_{\mathrm{trig}}$ estimated from the Co $t_{2g}$ on-site energies in scalar-relativistic calculations.
(b) Weights $|c_i|^2$ of the doublet in Eq.~(\ref{eq:doublet_projection}).
(c),(d) Contributions of the $c_2^4$ and $c_1^2c_3^2$ terms and the sum of the remaining quartic terms to $M_2^{(1)}$ and $M_4^{(1)}$, respectively.
Black curves show the sum of all quartic terms.
In (c) and (d), the perturbation operator in Eq.~\eqref{eq:D_orbital} is fixed to that obtained at $z_{\mathrm I}=0.240$.
}\label{fig:local_doublet_mechanism}
\end{figure}

Figure~\ref{fig:local_doublet_mechanism}(a) shows the trigonal splitting estimated from the scalar-relativistic onsite Hamiltonian.
$\omega_{\rm trig}$ is calculated from the energy splitting in $t_{2g}$ orbitals.
A positive $\omega_{\rm trig}$ favors $L_{\rm eff}^z=0$, while a negative value favors $L_{\rm eff}^z=\pm1$.

Diagonalization of $\mathcal H_{\rm ion}$ gives the lowest doublet in the form~\cite{Liu2020,ono2026microscopicdesignrulespin}
\begin{equation}
\begin{aligned}
\ket{\psi_+}&=c_1\ket{+1,-1/2}+c_2\ket{0,+1/2}+c_3\ket{-1,+3/2},\\
\ket{\psi_-}&=\hat T\ket{\psi_+}.
\end{aligned}
\label{eq:doublet_projection}
\end{equation}
In Fig.~\ref{fig:local_doublet_mechanism}(b), we show $z_I$ dependence of $c_i$. 
Our calculations reveal that $c_2$ and $c_3$ have a strong $z_I$ dependence.

To isolate the role of the local doublet, we fix the hopping parameters, position matrix elements, intermediate states, and excitation energies in Eq.~\eqref{eq:D_orbital} to those obtained at $z_{\mathrm I}=0.240$.
The matrix elements of the resulting operator between products of local Kramers doublets are fourth-order polynomials in the real coefficients $c_i$.
The leading terms are
\begin{equation}
\begin{aligned}
M_2^{(1)}(c_1,c_2,c_3)&=80.7\,c_2^4-202.1\,c_1^2c_3^2+\cdots,\\
M_4^{(1)}(c_1,c_2,c_3)&=82.5\,c_2^4-143.1\,c_1^2c_3^2+\cdots,
\end{aligned}
\label{eq:quartic_mixed}
\end{equation}
where coefficients are in $\mu\mathrm{C}/\mathrm{m}^2$, and the dots denote the remaining 13 terms. 


In Figs.~\ref{fig:local_doublet_mechanism}(c) and (d), we compare the two dominant quartic terms and the total of all terms in Eq.~(\ref{eq:quartic_mixed}).
As $z_{\mathrm I}$ increases toward the relaxed structure, the positive $c_2^4$ contribution rapidly decreases, while the negative $c_1^2c_3^2$ contribution becomes dominant, reversing the signs of both $M_2^{(1)}$ and $M_4^{(1)}$.
The remaining quartic terms are small.
Thus, the evolution of the local doublet alone explains the large negative $M$ contributions to the NN polarization coefficients near the relaxed structure.

\subsection{Ligand dependence of 3NN polarization}
\label{sec:ligand_dependence}

\begin{figure*}[!t]
\centering
\includegraphics[scale=0.85]{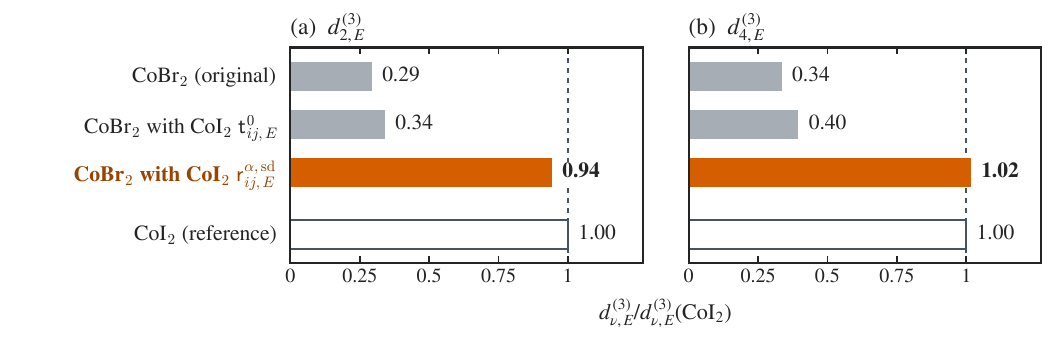}
\caption{3NN bond electric dipole coefficients $d_{2,E}^{(3)}$ (a) and $d_{4,E}^{(3)}$ (b) for the $E$ group at the common fractional ligand height $z_{\mathrm I}=z_{\mathrm{Br}}=0.240$.
Each coefficient is normalized to its value in CoI$_2$.
Each substitution uses the CoBr$_2$ model with either the spin-independent hopping parameters $\mathsf{t}_{ij,E}^0$ or the spin-dependent position matrix elements $\mathsf{r}_{ij,E}^{\alpha,\mathrm{sd}}$ taken from CoI$_2$.}
\label{fig:ligand_dependence}
\end{figure*}

To understand what controls the strength of the 3NN magnetoelectric coupling, we extend our calculations to CoBr$_2$.
Optimizing the Br position at the experimental lattice parameters ($a=3.728$~\AA, $c=6.169$~\AA) ~\cite{Wilkinson1959} yields $z_{\mathrm{Br}}\simeq0.240$, close to the relaxed value of $z_{\mathrm I}$ in CoI$_2$.
We therefore compare the two compounds at $z_{\mathrm I}=z_{\mathrm{Br}}=0.240$.
We construct the CoBr$_2$ model using the same Wannier projection and orbital and spin basis conventions as for CoI$_2$.
For the on-site Coulomb parameters, we adopt the cRPA values obtained for CoI$_2$.
Since the unit-cell volumes differ, we use the bond electric dipole coefficients $d_\nu^{(3)}=Vp_\nu^{(3)}$ for comparison.
We find that both $d_2^{(3)}$ and $d_4^{(3)}$ are larger in CoI$_2$, with the $E$ group accounting for $86\%$ and $80\%$ of the respective differences.

For a 3NN bond $ij$, $\mathsf{t}_{ij,E}$ and $\mathsf{r}_{ij,E}^{\alpha}$ denote the $4\times4$ $e_g$ blocks of the hopping and position matrices, respectively.
We separate these blocks into spin-independent ($0$) and spin-dependent ($\mathrm{sd}$) parts,
\begin{equation}
\begin{aligned}
\mathsf{t}_{ij,E} &= \mathsf{t}_{ij,E}^0+\mathsf{t}_{ij,E}^{\mathrm{sd}}, &
\mathsf{t}_{ij,E}^0 &= \tfrac12\operatorname{Tr}_s(\mathsf{t}_{ij,E})\otimes\sigma_0,\\
\mathsf{r}_{ij,E}^\alpha &= \mathsf{r}_{ij,E}^{\alpha,0}+\mathsf{r}_{ij,E}^{\alpha,\mathrm{sd}}, &
\mathsf{r}_{ij,E}^{\alpha,0} &= \tfrac12\operatorname{Tr}_s(\mathsf{r}_{ij,E}^\alpha)\otimes\sigma_0.
\end{aligned}
\label{eq:ligand_spin_split}
\end{equation}
Here $\operatorname{Tr}_s$ traces over spin at fixed orbital indices, and $\sigma_0$ is a $2 \times 2$ identity matrix.

Using Eq.~\eqref{eq:D_orbital}, we decompose the $E$ contribution $d_{\nu,E}^{(3)}$ into four terms arising from the combinations of spin-independent and spin-dependent hopping and position matrix elements.
For each compound, the local multiplets and charge excitation energies are kept fixed.
We find that the contribution from $\mathsf{t}_{ij,E}^0$ and $\mathsf{r}_{ij,E}^{\alpha,\mathrm{sd}}$ dominates in both compounds.

To identify which factor accounts for the difference between the two compounds, we replace either $\mathsf{t}_{ij,E}^0$ or $\mathsf{r}_{ij,E}^{\alpha,\mathrm{sd}}$ in the CoBr$_2$ model with the corresponding CoI$_2$ values, keeping all other parameters fixed.
Figure~\ref{fig:ligand_dependence} shows the resulting $d_{\nu,E}^{(3)}$, normalized to their respective values in CoI$_2$.
Replacing $\mathsf{t}_{ij,E}^0$ has little effect, whereas replacing $\mathsf{r}_{ij,E}^{\alpha,\mathrm{sd}}$ nearly reproduces the CoI$_2$ coefficients.
Thus, the larger 3NN magnetoelectric coupling in CoI$_2$ originates mainly from the spin-dependent position matrix elements between the $e_g$ orbitals.

As shown in Fig.~\ref{fig:co_wannier_functions}, the Co $e_g$ Wannier functions in the $d$-only model of CoI$_2$ have substantial I $p$ character.
To understand the ligand dependence of the spin-dependent position matrix elements, we consider a simple $d$--$p$ model for Co$X_2$ ($X=\mathrm{I},\mathrm{Br}$).
For a 3NN Co--$X$--$X$--Co path, we denote the Co $e_g$--ligand $p$ and ligand $p$--$p$ hopping parameters by $t_{pd}$ and $t_{pp}$, respectively.
Let $\Delta_{pd}$ be the difference between the mean on-site energies of the Co $e_g$ and ligand $p$ orbitals and $\lambda_X$ the SOC constant of ligand $X$.
In this $d$--$p$ model, third-order perturbation in the hopping parameters gives the effective spin-independent $d$--$d$ hopping $t^0_{ij} \sim t_{pd}^2t_{pp}/\Delta_{pd}^2$.

Then, to estimate the spin-dependent $d$--$d$ position matrix elements, we construct the Co-centered Wannier functions perturbatively from the Co $d$ and ligand $p$ orbitals and expand them as $|w_i\rangle=|w_i^{(0)}\rangle+|w_i^{(1)}\rangle+\cdots$, where the superscripts denote the order in $\lambda_X$.
The first-order contribution to the position matrix elements is given by
\begin{equation}
    r_{ij}^{\alpha,\mathrm{sd}}\simeq
    \langle w_i^{(0)}|\hat{r}^{\alpha}|w_j^{(1)}\rangle
    +\langle w_i^{(1)}|\hat{r}^{\alpha}|w_j^{(0)}\rangle.
\end{equation}
The ligand $p$ components of each Wannier function scale as $t_{pd}/\Delta_{pd}$ on the neighboring ligand and as $t_{pd}t_{pp}/\Delta_{pd}^2$ on the other ligand along the Co--$X$--$X$--Co path.
The first-order SOC corrections to these components introduce an additional factor of $\lambda_X/\Delta_{pd}$.
We approximate the position matrix elements in the atomic-orbital basis as
\begin{equation}
    \langle \ell m\sigma|\hat{r}^{\alpha}|\ell' m'\sigma'\rangle
    \simeq R_\ell^\alpha\delta_{\ell\ell'}\delta_{mm'}\delta_{\sigma\sigma'},
\end{equation}
where $|\ell m\sigma\rangle$ denotes an atomic orbital $m$ with spin $\sigma$ centered at an atomic position $\mathbf{R}_\ell$.
After orthogonalizing the Wannier functions to leading order, we obtain the effective spin-dependent $d$--$d$ position matrix elements
\begin{equation}
    r^{\alpha,\mathrm{sd}}_{ij}\sim \frac{h_\alpha\lambda_Xt_{pd}^2t_{pp}}{\Delta_{pd}^4},
\end{equation}
where $h_\alpha=R_\ell^\alpha-(R_i^\alpha+R_j^\alpha)/2$ is the $\alpha$ component of the ligand position measured from the midpoint of the 3NN Co--Co ($i$--$j$) bond.
Thus,
\begin{equation}
    \frac{r^{\alpha,\mathrm{sd}}_{ij}}{t^0_{ij}}
    \sim\frac{h_\alpha\lambda_X}{\Delta_{pd}^2}.
    \label{eq:rsd}
\end{equation}

To estimate $\Delta_{pd}$, we construct scalar-relativistic Wannier functions including both Co $3d$ and ligand $p$ orbitals for Co$X_2$.
The resulting $\Delta_{pd}$ values are 2.28 and 2.66~eV, respectively.
Together with the atomic SOC constants $\lambda_{\mathrm I}=0.628$~eV and $\lambda_{\mathrm{Br}}=0.305$~eV~\cite{KiessCorliss1959I,Tech1963Br}, these values give an I/Br ratio of 2.82 for $\lambda_X/\Delta_{pd}^2$.
Assuming comparable geometrical and orbital factors, Eq.~(\ref{eq:rsd}) suggests a similar I/Br ratio for $\|\bm r_{ij,E}^{\mathrm{sd}}\|_F/\|\mathsf{t}_{ij,E}^0\|_F$.
The ratio obtained from the $d$-only Wannier functions is 3.04, close to the above estimate.
Here, $\|M\|_F=\sqrt{\mathrm{Tr}(M^\dagger M)}$ denotes the Frobenius norm, and $\|\bm r_{ij,E}^{\mathrm{sd}}\|_F=\sqrt{\sum_\alpha\|\mathsf{r}_{ij,E}^{\alpha,\mathrm{sd}}\|_F^2}$.
Thus, the enhancement of the spin-dependent position matrix elements in CoI$_2$ can be understood in terms of the stronger ligand SOC and the smaller $p$--$d$ energy separation, which favors ligand $p$ admixture.
While the importance of ligand SOC was also demonstrated in MnI$_2$ and NiI$_2$~\cite{Wu2012,Fumega2022}, our analysis further highlights the role of the $p$--$d$ energy separation.

\section{Conclusions}

We derived polarization operators for the spin--orbit-entangled Kramers doublets in CoI$_2$ from a realistic multiorbital Hubbard model.
The resulting generalized KNB mechanism qualitatively accounts for the observed in-plane and out-of-plane polarization.
The two spiral states exhibit distinct polarization responses to spiral-plane rotation, with the in-plane polarization tracing a straight line for $\mathbf{q}_1$ and an ellipse for $\mathbf{q}_2$.

Near the relaxed structure, the polarization is dominated by 3NN bonds due to both the magnetic structure factors and the suppression of NN polarization.
Remarkably, the latter originates from cancellation between $e_g$--$e_g$ and mixed $t_{2g}$--$e_g$ contributions, controlled by the local Kramers-doublet composition.
Crystal-field effects can therefore alter the relative strengths of short- and long-range magnetoelectric couplings through changes in the local electronic states.

Comparison with CoBr$_2$ further demonstrates that magnetoelectric coupling can be enhanced through spin-dependent position matrix elements even when the hopping parameters are comparable.
Although spin-dependent single-ion polarization vanishes within a Kramers doublet, ligand hybridization can thus play an important role in intersite polarization.
Our perturbative analysis suggests that the ligand SOC and the $p$--$d$ energy separation control the strength of this contribution.

These findings suggest crystal-field and ligand engineering as complementary microscopic routes toward controlling the spatial hierarchy and strength of magnetoelectric couplings in multiferroics.

\section{Acknowledgments}
We acknowledge insightful comments from Dr.~J. Ieda and Dr.~S. Seki.

\bibliography{ref}
\end{document}